\documentclass[runningheads]{llncs}

\usepackage[T1]{fontenc}
\usepackage{cite}
\usepackage{amsmath,amssymb,amsfonts}
\usepackage{algorithm}
\usepackage{algpseudocode}
\usepackage{graphicx}
\usepackage{textcomp}
\usepackage{booktabs}
\usepackage{multirow}
\usepackage{ulem}
\usepackage{float}
\usepackage{hyperref}

\def\BibTeX{{\rm B\kern-.05em{\sc i\kern-.025em b}\kern-.08em
    T\kern-.1667em\lower.7ex\hbox{E}\kern-.125emX}}
\begin{document}

\title{BED: Boundary and Expansion Driven Framework for Accelerating Speech Generation}

\titlerunning{BED for Accelerating Speech Generation}

\author{Dongfu Song\inst{1} \and
Zhiyu Cui\inst{2} \and
Mingyu Zhao\inst{1} \and
Yixuan Zhou\inst{1} \and
Zijian Lin\inst{1} \and
Zhiyong Wu\inst{1}\thanks{Corresponding author.}}

\authorrunning{D. Song et al.}

\institute{Tsinghua Shenzhen International Graduate School, Shenzhen, China\\
\email{\{songdf24,zmy24,yx-zhou23,linzj24\}@mails.tsinghua.edu.cn},
\email{zywu@sz.tsinghua.edu.cn}
\and
Ant Group, Hangzhou, China\\
\email{cuizhiyu.czy@antgroup.com}}

\maketitle

\begin{abstract}
Diffusion and flow matching based text-to-speech (TTS) models have achieved strong generation quality across both non-autoregressive and autoregressive architectures, yet their iterative sampling process remains a major latency bottleneck. Average velocity modeling serves as an effective acceleration mechanism for flow-matching-based TTS models, while current methodologies typically rely on instantaneous velocity learning and static time-sampling strategies. 
In this work, we propose the Boundary and Expansion Driven (BED) framework, a unified approach designed to enhance the efficiency of average velocity modeling.
BED integrates boundary-condition-driven target reconstruction, which utilizes boundary condition to explicitly reconstruct short-interval targets, with a dynamic temporal-scale expansion strategy that facilitates a local-to-global curriculum learning process, thereby collectively bypassing the need for explicit instantaneous velocity learning.
Experimental results on F5-TTS and a DiTAR-style Flow Matching model demonstrate that our approach enables high-fidelity synthesis in only three sampling steps, consistently outperforming SplitMeanFlow while substantially reducing the Real-Time Factor (RTF).

\keywords{Speech Generation \and MeanFlow \and Text-to-Speech \and Average Velocity Modeling}
\end{abstract}

\section{Introduction}
\label{sec:intro}

Text-to-speech (TTS) has achieved rapid progress with diffusion and flow matching based generative models. Non-autoregressive systems such as F5-TTS~\cite{DBLP:conf/acl/ChenN0DWZ0025} directly generate continuous acoustic representations conditioned on text and reference speech, while continuous-valued autoregressive systems such as DiTAR~\cite{DBLP:conf/icml/Jia0CDWCZ0WWW25}, VibeVoice~\cite{DBLP:journals/corr/abs-2508-19205}, and VoxCPM~\cite{DBLP:journals/corr/abs-2509-24650} combine language-model conditions with local diffusion modules. Although these models differ in whether acoustic segments are generated in parallel or autoregressively, they share the same practical bottleneck: high-quality synthesis usually requires repeatedly evaluating a denoising or velocity network.

The multi-step iterative nature of diffusion and flow matching therefore constitutes a general latency challenge for modern TTS systems. In non-autoregressive models, the entire utterance must be refined through many sampling steps; in autoregressive models, the same iterative sampler is further invoked for each predicted acoustic segment, compounding the cost. To improve inference efficiency, recent methods have focused on reducing the number of function evaluations (NFE). Specifically, Consistency Models \cite{DBLP:conf/icml/SongD0S23,DBLP:conf/iclr/SongD24,DBLP:conf/iclr/LuS25} introduce a paradigm that enforces output consistency for points along the same trajectory to facilitate few-step generation, while the Shortcut Model \cite{DBLP:conf/iclr/FransHLA25} equates a single prediction step with two consecutive half-steps. Most notably, MeanFlow \cite{DBLP:conf/nips/GengDBKH25} has emerged as a promising solution to significantly bridge the quality gap between few-step and multi-step generation. This approach learns average velocity, defined as the displacement between time steps $t$ and $r$ divided by the interval, given by $u(z_t, r, t) \triangleq \frac{1}{t - r} \int_r^t v(z_\tau, \tau) \, d\tau$.

However, two distinct limitations exist in current approaches \cite{DBLP:conf/nips/GengDBKH25,DBLP:conf/cvpr/GengLWSKH26,DBLP:journals/corr/abs-2507-16884,DBLP:journals/corr/abs-2510-20771} for average velocity modeling. First, these models are constrained to learn $u(z_t, r, t) = v(z_t, t)$ (where $r = t$) with a high probability.
Although prior studies \cite{DBLP:conf/nips/GengDBKH25,DBLP:conf/cvpr/KimGBEKTSN26} suggest this aids in learning average velocity, a key discrepancy persists: since inference depends exclusively on average velocity (where $r \neq t$), the instantaneous component is rendered superfluous. The second limitation is the use of static time-sampling strategies in training. Learning average velocity across large time intervals with a fixed sampling strategy is detrimental, particularly given findings in \cite{DBLP:conf/cvpr/KimGBEKTSN26} that training on small time scales is instrumental in boosting performance on larger scales.


\begin{figure}[t]
\centering
\includegraphics[width=0.9\linewidth]{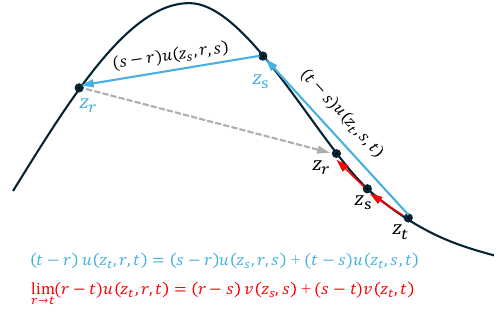}
\caption{
Illustration of average velocity modeling.  
Arrows labeled $\mathbf{u}$ represent average velocities, arrows labeled $\mathbf{v}$ denote instantaneous velocities, and $r, s, t$ indicate distinct timesteps in the diffusion process. The dashed line denotes the limit as $r \to t$. Below the figure, the Interval Splitting Consistency identity~\cite{DBLP:journals/corr/abs-2507-16884} formalizes the relationship among average velocities, while the boundary equation defines the connection between average and instantaneous velocities.}
\label{Fig 1}
\end{figure}

Motivated by these observations, we propose a unified approach characterized by two distinct design strategies regarding target formulation and training dynamics. Primarily, we introduce boundary-condition-driven target reconstruction. Instead of forcing the model to learn instantaneous velocity, boundary condition ($u(z_t, t, t) = v(z_t, t)$) is applied to the Interval Splitting Consistency identity \cite{DBLP:journals/corr/abs-2507-16884} to explicitly reconstruct the short-interval average velocity. As illustrated in Fig.\ref{Fig 1}, this provides a theoretically grounded initialization: $\lim_{r \to t}(r-t)u(z_t, r, t) = (r - s) v(z_s, s) + (s-t) v(z_t, t)$, effectively bypassing the redundant learning of instantaneous targets while driving rapid convergence at short temporal scales. Leveraging the short-interval representations obtained from the first strategy, the dynamic temporal-scale expansion is then introduced. The model initially focuses on learning average velocity within narrow intervals and progressively expands the sampling horizon to the full domain as training stabilizes.

Our contributions are summarized as follows:
\begin{itemize}
    \item We formulate BED as an architecture-flexible acceleration framework for flow-matching-based TTS models, requiring only the replacement of the original single time input with two time inputs while preserving all other conditions.
    \item We propose Boundary and Expansion Driven framework (BED), which couples boundary-condition-driven target reconstruction with dynamic temporal-scale expansion to significantly accelerate convergence and reduce inference steps.
    \item Experimental results on F5-TTS and a DiTAR-style Flow Matching model indicate that BED achieves three-step sampling with better robustness, speaker similarity, and perceptual quality than SplitMeanFlow.
\end{itemize}

\section{Related Work}
\subsection{Diffusion and Flow Matching Based Speech Synthesis}

Diffusion and flow matching have become important generative backbones for high-quality speech synthesis because they model continuous acoustic distributions directly. A growing family of TTS systems therefore generates continuous speech features through iterative denoising or velocity prediction. Non-autoregressive approaches such as F5-TTS~\cite{DBLP:conf/acl/ChenN0DWZ0025} learn to transform noise into speech representations under text and reference-audio conditions, removing the need for discrete acoustic tokens or explicit duration modeling. In parallel, continuous-valued autoregressive (AR) approaches avoid the quantization loss of discrete-valued AR models~\cite{DBLP:journals/taslp/BorsosMVKPSRTGTZ23,DBLP:journals/corr/abs-2301-02111,DBLP:journals/corr/abs-2412-10117,DBLP:journals/corr/abs-2406-02430,DBLP:conf/aaai/ZhouZHZWDS26,DBLP:journals/corr/abs-2509-02020}, while eliminating the need for predetermined synthesis duration and naturally supporting streaming synthesis.
Early mel-spectrogram-based continuous AR methods like MELLE~\cite{DBLP:conf/acl/MengZ0CHHL0ZWMW25} remain constrained by oversimplified distributional assumptions. Subsequent studies have combined diffusion processes into AR speech modeling, extending continuous-valued modeling beyond mel-spectrogram representations.

ARDiT~\cite{DBLP:journals/corr/abs-2406-05551} leverages a text-conditioned DiT with a masking mechanism to sample multiple tokens, albeit with substantial computational costs due to its reliance on a heavy Transformer backbone. In a different structural approach, DiTAR\cite{DBLP:conf/icml/Jia0CDWCZ0WWW25} introduces a patch-based architecture utilizing a bidirectional local diffusion Transformer for fine-grained refinement, while VibeVoice\cite{DBLP:journals/corr/abs-2508-19205} and CLEAR\cite{wu2025clear} leverage a next-token diffusion framework equipped with a lightweight diffusion head.
To address the stability-expressivity trade-off, VoxCPM\cite{DBLP:journals/corr/abs-2509-24650} proposes a framework that employs hierarchical semantic-acoustic modeling with semi-discrete residual representations. 
However, these approaches share a common limitation: the reliance on the iterative nature of diffusion or flow matching processes. This bottleneck appears in both non-autoregressive and autoregressive TTS systems, and becomes especially costly when the sampler is repeatedly invoked over long utterances or acoustic segments.

\subsection{Flow Matching and MeanFlow}

Flow Matching\cite{DBLP:conf/iclr/AlbergoV23,DBLP:conf/iclr/LipmanCBNL23,DBLP:conf/iclr/LiuG023} is a generative paradigm that learns a velocity field to construct a continuous trajectory, transporting samples from a simple prior distribution to the complex target data distribution.
Although Flow Matching offers distinct advantages over traditional denoising baselines\cite{DBLP:conf/nips/HoJA20}, its reliance on multi-step sampling creates a latency bottleneck. This has spurred a wave of research into few-step modeling, designed to deliver rapid inference while preserving the high-quality sampling capabilities of the framework.


MeanFlow\cite{DBLP:conf/nips/GengDBKH25} proposes a principled one-step generative framework that models average velocity rather than instantaneous velocity, employing a mathematically derived MeanFlow Identity to formulate a robust and interpretable training objective. Subsequent works have significantly refined this paradigm: AlphaFlow~\cite{DBLP:journals/corr/abs-2510-20771} employs a curriculum strategy to resolve optimization conflicts between trajectory matching and MeanFlow objectives, while Improved Mean Flows~\cite{DBLP:conf/cvpr/GengLWSKH26} enhances stability by recasting the objective as a loss on the instantaneous velocity. Furthermore, SplitMeanFlow~\cite{DBLP:journals/corr/abs-2507-16884} provides a theoretical alternative by deriving a purely algebraic Interval Splitting Consistency, eliminating the need for differential operators. However, these approaches still rely on learning instantaneous velocity $u(z_t,t,t) = v(z_t,t)$, a target unused during inference, thereby misallocating training resources and wasting finite parameters on encoding superfluous knowledge.

\section{Method}

In this section, we present BED as a general acceleration framework for flow-matching-based TTS models. We assume a pre-trained high-fidelity teacher $\mathcal{M}_{\text{teacher}}$ that predicts the instantaneous velocity field $v(z_t,t,c)$ under arbitrary speech-generation conditions $c$, such as text, speaker prompt, reference audio, duration, or previous acoustic context. BED converts this teacher into a student $\mathcal{M}_{\text{student}}$ that predicts average velocity $u(z_t,r,t,c)$ by changing only the time interface from one input $t$ to two inputs $(r,t)$; all other conditioning signals and network pathways are kept unchanged. Following this overview, this section first defines the model interface and BED conversion, and then details the training algorithms, incorporating boundary-condition-driven target reconstruction and dynamic temporal-scale expansion.

\subsection{Model Interface and BED Conversion}

BED applies to flow-matching-based TTS models whose generative module is conditioned on a flow time $t$ and predicts an instantaneous velocity. Given paired text-speech data $\{T, A\}$, where $T$ denotes the text sequence and $A$ the raw audio waveform, each base TTS model constructs its own non-time condition $c$ from text, reference speech, speaker information, or acoustic history. For F5-TTS, $c$ includes text and reference-speech conditions; for the DiTAR-style Flow Matching model, $c$ includes the language-model hidden state, previous continuous speech tokens, and other local acoustic context.

\begin{figure}[t]
\centering
\includegraphics[width=\linewidth]{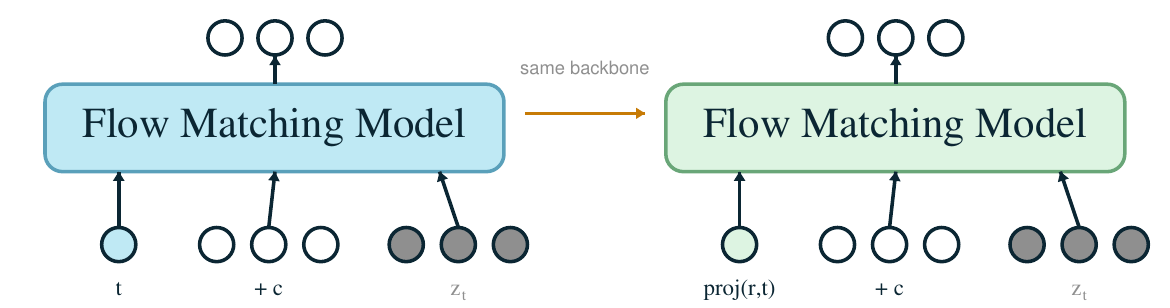}
\caption{Flow matching in TTS and the BED conversion. BED keeps the same backbone and conditions $c$, replacing only the time input $t$ with $\mathrm{proj}(r,t)$ for average-velocity modeling.}
\label{fig:fm_tts_bed}
\end{figure}

The original generator can be written as $v_\theta(z_t,t,c)$. BED keeps $z_t$ and $c$ unchanged and trains a student $u_\theta(z_t,r,t,c)$ to model the average velocity over the interval from $t$ to $r$. As shown in Fig. \ref{fig:fm_tts_bed}, the conversion principle is deliberately minimal: the original time embedding for $t$ is replaced by a two-time embedding for $(r,t)$, while the text encoder, speaker/reference encoder, acoustic condition, history condition, and backbone architecture remain unchanged. Thus, the same interface applies to both non-autoregressive and autoregressive flow-matching-based TTS models.

For the teacher models used in this work, rectified flow matching \cite{DBLP:conf/iclr/LipmanCBNL23,DBLP:conf/iclr/LiuG023,DBLP:journals/corr/abs-2407-05407} is adopted, whose forward process is defined as:
\begin{equation}
    x_t = (1 - t)\varepsilon + t x_0, \label{eq2}
\end{equation}
where $x_0 \sim q(x_0)$ denotes the ground-truth data distribution, $\varepsilon \sim \mathcal{N}(0, I)$ is a standard Gaussian noise vector, and timestep $t \in [0, 1]$. The model is trained by minimizing the conditional flow matching loss:
\begin{equation}
    \mathcal{L}_{\mathrm{FM}} = \mathbb{E}_{t, x_0, \varepsilon, c} \left[ \left\| v_\theta(x_t, t, c) - v(x_t, t) \right\|^2 \right]. \label{eq3}
\end{equation}

In implementation, the student is initialized from the corresponding teacher. For the F5-TTS experiment, the original non-autoregressive flow-matching backbone and its text/reference conditions are retained. For the DiTAR-style Flow Matching experiment, a causal VAE encoder\cite{DBLP:journals/corr/abs-2509-24650} processes audio into a continuous latent sequence, and the Qwen2.5\cite{DBLP:journals/corr/abs-2412-15115}-based language model, aggregation encoder, and LocDiT are kept unchanged. Thus, BED can be viewed as an average-velocity training layer on top of an existing TTS generator, rather than a new TTS architecture.

\subsection{Boundary and Expansion Driven Average-Velocity Learning}

Given the converted student $u_\theta(z_t,r,t,c)$, BED trains the average-velocity model by redesigning the learning process around two complementary principles: boundary reconstruction and temporal expansion. The Interval Splitting Consistency used in SplitMeanFlow~\cite{DBLP:journals/corr/abs-2507-16884} provides an algebraic way to relate average velocities across different temporal intervals:
\begin{equation}
    (r - t)u(z_t, r, t) = (r - s) u(z_s, r, s) + (s-t)u(z_t, s, t).\label{eq4}
\end{equation}
However, using this identity alone leaves two training issues unresolved. First, the shortest-interval average velocities are not explicitly supervised and are instead tied to the boundary case $u(z_t,t,t)=v(z_t,t)$, which encourages high-probability learning of an instantaneous velocity target that is not directly used during average-velocity inference. Second, static interval sampling exposes the model to large temporal spans before local average-velocity estimates become reliable. BED addresses these two issues by turning average-velocity learning into a progressive construction process: it first builds explicit local targets through Boundary-Condition-Driven Target Reconstruction (BTR), and then expands the temporal span through Dynamic Temporal-Scale Expansion (DTE).

\textbf{Boundary-Condition-Driven Target Reconstruction (BTR).} BTR converts the boundary condition from a point-wise instantaneous target into an explicit short-interval average-velocity target. Instead of treating the instantaneous velocity as the direct training objective, BED leverages it to reconstruct the average velocity over a small interval. For sufficiently small intervals $\Delta t$, \eqref{eq4} decomposes the average velocity into two finer sub-intervals. Under the boundary condition 
$u(z_t, t, t) = v(z_t, t)$, these sub-interval average velocities are then replaced by the instantaneous velocities predicted by the teacher model, resulting in:
\begin{equation}
    \lim_{r \to t}u(z_t, r, t) = (1 - \lambda) v(z_s, s) + \lambda v(z_t, t).\label{eq5}
\end{equation}
where $\lambda = \frac{s - t}{r - t} \in [0, 1]$.

The overall training process is outlined in Algorithm \ref{alg1}, which optimizes the distillation loss $\mathcal{L}_{\text{distill}}$. In this setup, $\Delta t_0$ represents the minimal time interval, set to 0.1. 
Regarding the guidance strategy, the student model does not employ CFG, whereas the teacher generates instantaneous velocity targets using a fixed CFG scale.

\begin{algorithm}[h]
\caption{Boundary-Condition-Driven Target Reconstruction}
\label{alg1}
\begin{algorithmic}[1]
\Require Neural network $u_\theta$, teacher model $M_{\text{teacher}}$, a batch of data $x$, condition $c$ from the base TTS model.
\State Sample time points $r$ and $t$ such that $0 \le t \le r \le 1$ and $r - t \leq \Delta t_0$. 
\State Sample $\lambda \sim \mathcal{U}(0,1)$, set $s = (1 - \lambda)t + \lambda r$.
\State Sample prior $\epsilon \sim \mathcal{N}(0, I)$.
\State Construct flow path point at time $t$: $z_t = (1 - t)\epsilon + tx$.
\State $v_2 \gets M_{\text{teacher}}(z_t, t, c)$
\State $z_s \gets z_t + (s - t) v_2$
\State $v_1 \gets M_{\text{teacher}}(z_s, s, c)$
\State $\text{target} \gets (1 - \lambda) v_1 + \lambda v_2$
\State $\mathcal{L}_{\text{distill}} = \| u_\theta(z_t, r, t, c) - \text{sg}(\text{target}) \|$
    \Comment{sg is the stop gradient function.}
\State Update $\theta$ using the gradient of $\mathcal{L}_{\text{distill}}$
\end{algorithmic}
\end{algorithm}

\textbf{Dynamic Temporal-Scale Expansion (DTE).} DTE further turns interval learning into a curriculum, where the model first learns stable local dynamics and then progressively extends to larger temporal spans. Specifically, a dynamic interval span $\Delta t$ is introduced, whose upper bound $\Delta t_{max}$ is governed by the following curriculum schedule:
\begin{equation}
    \Delta t_{max}(\tau) = min(\alpha\tau + \Delta t_{0},1.0),\label{eq6}
\end{equation}
where $\tau$ denotes the training step, $\alpha$ determines the expansion rate, and $\Delta t_{0}$ represents the initial minimum span. During sampling, $\Delta t_{max}$ gradually increases, facilitating a local-to-global curriculum learning process.

With this schedule, the self-referential MeanFlow target in \eqref{eq4} is optimized only over intervals whose scale is consistent with the current curriculum stage, as formulated in Algorithm \ref{alg2}.

\begin{algorithm}[H]
\caption{Dynamic Temporal-Scale Expansion}
\label{alg2}
\begin{algorithmic}[1]
\Require Neural network $u_\theta$, a batch of data $x$, condition $c$ from the base TTS model.
\State Sample time interval $\Delta t \sim \mathcal{U}(0, \Delta t_{max})$, where $\Delta t_{max} = min(\alpha\tau + \Delta t_{0},1.0)$.
\State Sample time points $r$ and $t$ such that $0 \le t \le r \le 1$ and $r - t = \Delta t$.
\State Sample $\lambda \sim \mathcal{U}(0,1)$, set $s = (1 - \lambda)t + \lambda r$.
\State Sample prior $\epsilon \sim \mathcal{N}(0, I)$.
\State Construct flow path point at time $t$: $z_t = (1 - t)\epsilon + tx$.

\State $u_2 \gets u_\theta(z_t, s, t, c)$
\State $z_s \gets z_t + (s - t) u_2$
\State $u_1 \gets u_\theta(z_s, r, s, c)$
\State $\text{target} \gets (1 - \lambda) u_1 + \lambda u_2$

\State $\mathcal{L}_{\text{mf}} = \| u_\theta(z_t, r, t, c) - \text{sg}(\text{target}) \|$
    \Comment{sg is the stop gradient function.}
\State Update $\theta$ using the gradient of $\mathcal{L}_{\text{mf}}$
\end{algorithmic}
\end{algorithm}

The overall training objective is formulated as a weighted sum of the distillation and MeanFlow losses:
\begin{equation}
    \mathcal{L} = w_1\mathcal{L}_{\text{distill}} + w_2\mathcal{L}_{\text{mf}}.\label{eq7}
\end{equation}

Given that large-$\Delta t$ average velocities are derived from small-$\Delta t$ components, equal weights ($w_1=w_2=0.5$) are assigned to mitigate target drift within the self-supervised framework. This configuration ensures a balanced optimization focus, effectively prioritizing the accurate modeling of local dynamics.

In implementation, the student model is initialized with weights from the teacher model to ensure a favorable starting point. Both $t$ and $r$ are encoded via embedding layers, concatenated along the final dimension, and subsequently mapped through a linear projection. Crucially, this projection layer employs a specific diagonal weight initialization $\mathbf{W}$ such that the projected time condition initially equals the original single-time embedding of $t$, following the design in \cite{DBLP:journals/corr/abs-2510-07979}:
\begin{equation}
\mathbf{W} = \begin{bmatrix} D_{\text{diag}} & 0 \end{bmatrix},\label{eq8}
\end{equation}
where $D_{\text{diag}}$ indicates a diagonal matrix. This ensures the model's behavior aligns with the original flow matching formulation at the onset of training, facilitating a seamless transition to the MeanFlow objective without changing the base model's non-time conditions.

\section{Experiments}

\begin{table}[t]
\centering
\caption{Objective evaluation results on the Seed-TTS-Eval Benchmark. FM denotes Flow Matching, and SMF denotes SplitMeanFlow.}
\label{tab:zero_shot_performance}

\resizebox{\textwidth}{!}{%
\begin{tabular}{l c c c c c c c c}
\toprule
\multirow{2}{*}{Model} & \multirow{2}{*}{Training Data} & \multirow{2}{*}{NFE} & \multicolumn{2}{c}{EN} & \multicolumn{2}{c}{ZH} & \multirow{2}{*}{UTMOS$\uparrow$} & \multirow{2}{*}{RTF$\downarrow$} \\
\cmidrule(lr){4-5} \cmidrule(lr){6-7} 
& & & WER$\downarrow$ & SIM(\%)$\uparrow$ & WER$\downarrow$ & SIM(\%)$\uparrow$ & & \\
\midrule
F5-TTS & Emilia & 32 & 1.87 & 67.0 & 1.64 & 76.0 & 3.2089 & 0.170 \\
F5-TTS + SMF & Emilia & 3 & 2.307 & 54.5 & 1.652 & 67.6 & 3.1450 & 0.032 \\
F5-TTS + BED & Emilia & 3 & \textbf{2.000} & \textbf{58.0} & \textbf{1.640} & \textbf{68.0} & \textbf{3.2000} & \textbf{0.032} \\
\midrule
DiTAR-style FM & Emilia & 10 & 3.22 & 63.4 & 1.289 & 70.4 & 3.20 & 0.224 \\
DiTAR-style FM + SMF & Emilia & 3 & 3.724 & 61.5 & 1.350 & 68.1 & 2.78 & 0.178 \\
DiTAR-style FM + BED & Emilia & 3 & \textbf{3.323} & \textbf{62.1} & \textbf{1.284} & \textbf{69.3} & \textbf{2.82} & \textbf{0.178} \\
\bottomrule
\end{tabular}
}
\end{table}

\begin{table}[t]
\centering
\caption{Ablation study of BED components on the DiTAR-style Flow Matching model.}
\label{tab:ablation}
\resizebox{\textwidth}{!}{%
\begin{tabular}{l c c c c c}
\toprule
Method & EN WER$\downarrow$ & EN SIM(\%)$\uparrow$ & ZH WER$\downarrow$ & ZH SIM(\%)$\uparrow$ & UTMOS$\uparrow$ \\
\midrule
BED & \textbf{3.323} & \textbf{62.1} & \textbf{1.284} & \textbf{69.3} & \textbf{2.82} \\
w/o BTR & 3.581 & 61.7 & 1.341 & 68.6 & 2.81 \\
w/o DTE & 3.542 & \textbf{62.1} & 1.338 & 69.0 & \textbf{2.82} \\
\bottomrule
\end{tabular}
}
\end{table}

\subsection{Experimental Setup}

\textbf{Training and Evaluation Dataset.} This study employs the open-source Emilia dataset \cite{DBLP:conf/slt/HeSWLGHLYLSWCZW24} for training the base TTS models and the subsequent average-velocity modules. 
Adhering to F5-TTS \cite{DBLP:conf/acl/ChenN0DWZ0025}, the corpus is filtered to exclude transcription failures and misclassified speech. 
Subsequently, the data are restricted to English and Chinese, with any segments containing special symbols discarded.
This rigor yields a refined training set of approximately 95k hours.

The objective evaluation set adopts the open-source Seed-TTS-eval Benchmark. This dataset consists of 1,000 English samples sourced from Common Voice \cite{DBLP:conf/lrec/ArdilaBDKMHMSTW20} and 2,000 Mandarin samples extracted from DiDiSpeech \cite{DBLP:conf/icassp/GuoWJLZZLGZHL21}, designed to assess model performance across varying linguistic contexts. Each sample comprises a 3--20 second reference speech segment from a single speaker paired with its corresponding target text. Performance is evaluated by comparing synthesized speech against ground-truth references.

\textbf{Evaluation Metrics.} Objective evaluation employs Word Error Rate (WER), Speaker Similarity (SIM), UTMOS, and Real-Time Factor (RTF) as core metrics. WER is computed via automatic speech recognition using Whisper-large-v3 \cite{DBLP:conf/icml/RadfordKXBMS23} for English utterances and Paraformer-zh \cite{DBLP:conf/interspeech/GaoLWLSCLZDZ23} for Chinese utterances. SIM is derived by fine-tuning WavLM-large \cite{DBLP:journals/jstsp/ChenWCWLCLKYXWZ22} to extract speaker embeddings, then calculating the cosine similarity between test and reference speeches; all SIM values are reported as percentages. UTMOS measures predicted perceptual naturalness. RTF is calculated under identical hardware settings and averaged across the Seed-Eval test set. In addition, we conduct a human perceptual evaluation using a 5-point Mean Opinion Score (MOS) scale with 10 raters, each reviewing 15 randomized samples. The subjective metrics include naturalness (N-MOS) and speaker similarity (S-MOS).

\textbf{Training Details.} We evaluate BED on two representative TTS generators: F5-TTS, a non-autoregressive flow-matching model, and a DiTAR-style continuous-valued autoregressive model. Different from the original DiTAR, which is trained with a diffusion objective, our continuous-valued autoregressive model adopts Flow Matching training while preserving the DiTAR-style conditioning and local generation architecture. For each model, BED starts from the corresponding pre-trained teacher, keeps all non-time conditioning pathways unchanged, and trains only the converted average-velocity generator with the two-time input $(r,t)$. The learning rate is fixed at $1 \times 10^{-4}$ for the second-stage average-velocity training.

\subsection{Experimental Results}

\textbf{Objective Evaluation.} Table \ref{tab:zero_shot_performance} summarizes the objective evaluation results.
Across both model families, BED improves over SplitMeanFlow (SMF) at the same three-step sampling budget. On F5-TTS, BED reduces English WER from 2.307 to 2.000, improves English SIM from 54.5 to 58.0, matches the original model on Chinese WER, and recovers UTMOS from 3.1450 to 3.2000 while maintaining the same RTF of 0.032 as SMF. On the DiTAR-style Flow Matching model, BED reduces English WER from 3.724 to 3.323 and Chinese WER from 1.350 to 1.284, while improving speaker similarity from 61.5 to 62.1 for English and from 68.1 to 69.3 for Chinese. These results demonstrate that BED is not tied to a specific autoregressive architecture: the same two-time average-velocity conversion improves both non-autoregressive and autoregressive flow-matching-based TTS models.

\begin{figure}[t]
\centering
\includegraphics[width=0.9\linewidth]{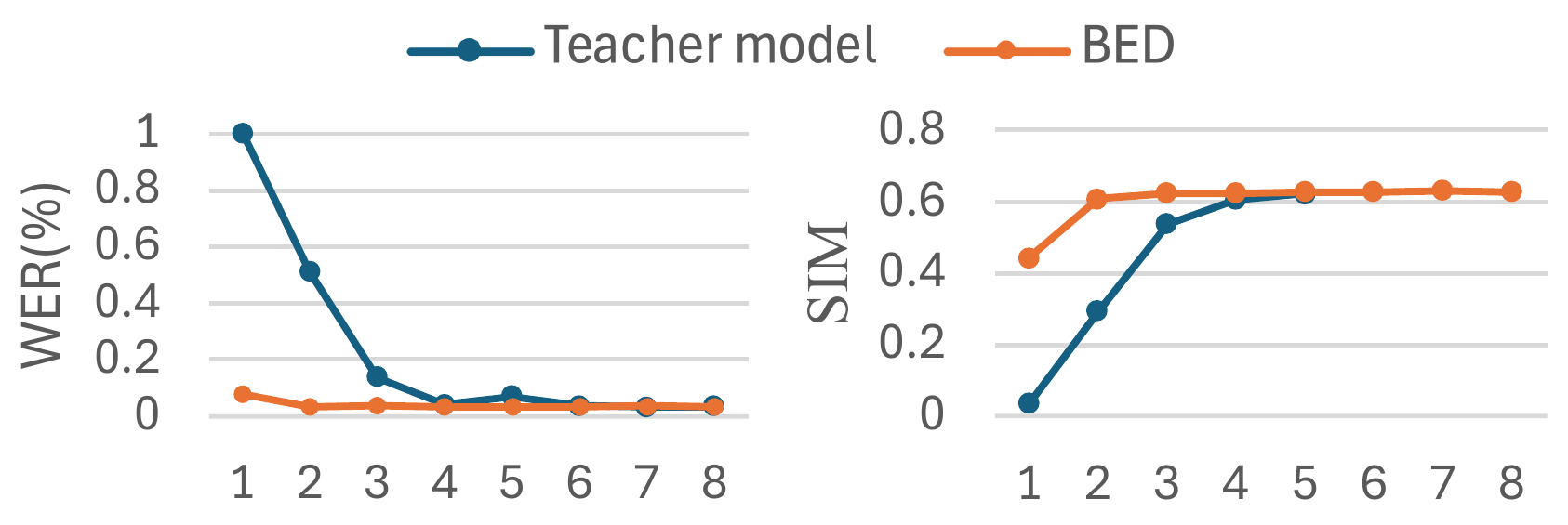}
\caption{English WER (left) and Speaker Similarity (right) versus NFE under the DiTAR-style Flow Matching setting.}
\label{fig:nfe}
\end{figure}

\textbf{NFE Selection.} Fig. \ref{fig:nfe} illustrates the trade-off between sampling steps and generation quality under the DiTAR-style Flow Matching setting. Increasing NFE generally improves quality, but the gain becomes limited after three steps. We therefore set NFE to 3 for BED and SMF in the main comparison, which provides a strong quality-efficiency balance while substantially reducing inference cost relative to the teacher sampler.

\begin{table}[t]
\centering
\caption{Human subjective evaluation in terms of naturalness and speaker similarity under the DiTAR-style Flow Matching setting.}
\label{tab:subjective_performance}
\begin{tabular}{l c c c c}
\toprule
\multirow{2}{*}{Method} & \multicolumn{2}{c}{EN} & \multicolumn{2}{c}{ZH} \\
\cmidrule(lr){2-3} \cmidrule(lr){4-5} 
& N-MOS & S-MOS & N-MOS & S-MOS  \\
\midrule
Teacher model & 3.80 & 3.88 & 3.77 & 3.84  \\
\midrule
SplitMeanFlow & 3.63 & 3.65 & 3.54 & 3.68 \\
BED & \textbf{3.68} & \textbf{3.77} & \textbf{3.74} & \textbf{3.78} \\
\bottomrule
\end{tabular}
\end{table}

\textbf{Subjective Evaluation.} Table \ref{tab:subjective_performance} reports the human MOS results under the DiTAR-style Flow Matching setting. BED consistently outperforms SplitMeanFlow across both languages in naturalness and speaker similarity, confirming that the objective improvements translate to human-perceived speech quality. The remaining gap to the teacher model is modest given the substantial reduction in sampling steps.

\textbf{Ablation Study.} Table \ref{tab:ablation} verifies the efficacy of the two key components on the DiTAR-style Flow Matching model. Removing BTR degrades English WER from 3.323 to 3.581 and Chinese WER from 1.284 to 1.341, indicating that reconstructing short-interval targets from the boundary condition provides a stronger initialization than directly relying on instantaneous-target learning. Removing DTE also worsens English and Chinese WER, confirming that progressive temporal-scale expansion helps the model learn average velocity from local intervals to larger intervals. The full BED configuration achieves the best overall balance across WER, SIM, and UTMOS.

\begin{figure}[t]
\centering
\includegraphics[width=0.9\linewidth]{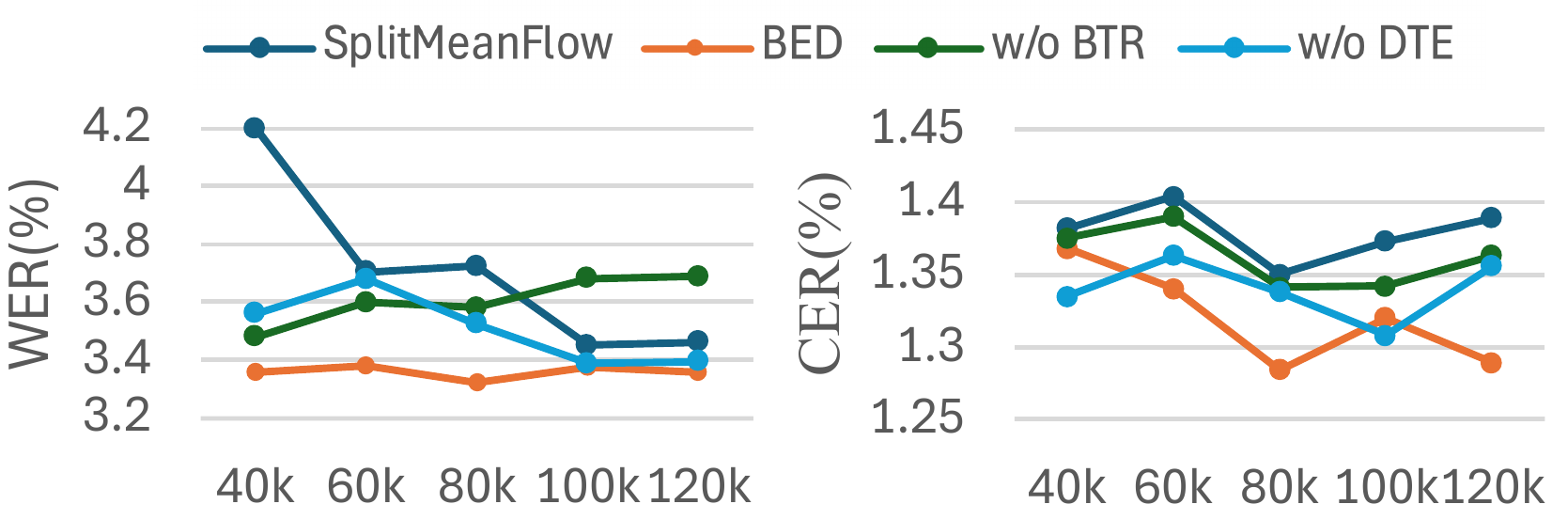}
\caption{Training dynamics of English WER (left) and Chinese WER (right) under the DiTAR-style Flow Matching setting.}
\label{fig:step}
\end{figure}

Fig. \ref{fig:step} further tracks the training dynamics of the full model and its ablated variants under the DiTAR-style Flow Matching setting. BED reaches lower error rates earlier than the weakened variants, showing that BTR improves the reliability of short-interval supervision while DTE stabilizes the expansion toward larger temporal intervals. This dynamic evidence complements Table \ref{tab:ablation} and explains why the two components are most effective when used together.

\section{Conclusion}

We introduce BED, an architecture-flexible framework for accelerating flow-matching-based TTS models. BED preserves the original architecture and speech conditions of a base generator, while replacing the single-time prediction interface with a two-time average-velocity formulation. By combining boundary-condition-driven target reconstruction with dynamic temporal-scale expansion, BED enables reliable local-to-global average-velocity learning and supports high-quality three-step generation. Experiments on F5-TTS and a DiTAR-style Flow Matching model show that BED consistently outperforms SplitMeanFlow in robustness, speaker similarity, and UTMOS under the same sampling budget, demonstrating its potential for efficient and high-quality flow-matching-based speech synthesis. Extending BED to standard diffusion or DDPM-style TTS backends remains an important direction for future work.

\subsubsection*{Acknowledgments.}
This work was supported by National Natural Science Foundation of China (62076144) and Ant Group.

\subsubsection*{Disclosure of Interests.}
The authors have no competing interests to declare that are relevant to the content of this article.

\bibliographystyle{splncs04}
\bibliography{references}

\end{document}